\documentclass{aa}

\usepackage{booktabs}

\newcommand{\xmm}{{\it XMM-Newton}}

\newcommand{\kepler}{{\it Kepler}}

\newcommand{\ginga}{{\it Ginga}}

\usepackage{float}

\begin{document}

\title{Accretion disc evolution during transition from high to low state in dwarf nova V1504\,Cyg seen in fast variability observed by \kepler\ and disc instability simulations}
\titlerunning{Accretion disc evolution in V1504\,Cyg using fast variability}
\authorrunning{Dobrotka et al.}

\author{A.~Dobrotka \inst {1}, M.~Kimura \inst {2}, S.~Ad\'amek \inst {3}, J.~Magdolen \inst {1} and H.~Negoro \inst {4}}

\offprints{A.~Dobrotka, \email{andrej.dobrotka@stuba.sk}}

\institute{Advanced Technologies Research Institute, Faculty of Materials Science and Technology in Trnava, Slovak University of Technology in Bratislava, Bottova 25, 917 24 Trnava, Slovakia
\and
Advanced Research Center for Space and Technology, College of Science and Engineering, Kanazawa University, Kakuma, Kanazawa, Ishikawa 920-1192, Japan
\and
Department of Theoretical Physics and Astrophysics, Faculty of Science, Masaryk University, Kotlářská 2, 611 37 Brno, Czech Republic
\and
Department of Physics, College of Science and Technology, Nihon University, 1-8 Kanda-Surugadai, Chiyoda-ku, Tokyo 101-8308, Japan
}

\date{Received / Accepted}

\abstract
{}
{We studied the time evolution of the characteristic break frequency $f_{\rm b}$ of the optical fast variability of the dwarf nova V1504\,Cyg during transition from outburst to the quiescence. This complements previous work where time evolution of $f_{\rm b}$ was tracked in nova-like system MV\,Lyr during transition from high to low optical state. Both unique tracks of frequency evolution were possible thanks to high cadence and high quality data with a long time span from \kepler\ spacecraft.}
{We divided the outburst light curve into small segments and using frequency and time domain methods we measured $f_{\rm b}$ of the fast variability. We studied the evolution of $f_{\rm b}$ during transition from high to low optical state and using numerical simulations of the disc instability we searched for $f_{\rm b}$ sources.}
{The $f_{\rm b}$ shows a two-stage evolution. At the top of the outburst it first rises and has values around log($f_{\rm b}$/Hz) = -3. After that it jumps to log($f_{\rm b}$/Hz) = -2.72 and decreases smoothly to approximately log($f_{\rm b}$/Hz) = -3.38. Probably two sources are at work during this two step process. First the hot disc before the cooling front is the probable source of $f_{\rm b}$. After the outburst maximum, $f_{\rm b}$ evolution follows the radial position of the cooling front. After the evaporation starts, $f_{\rm b}$ continues to follow the radial position of the inner disc edge. This points towards the cool disc or its inner edge as a source. Alternatively, a different source localised within the disc but not reaching the white dwarf (e.g. accretion stream overflow) and radiating on the thermal time scale is possible, but such a structure is still unknown. Finally, while $f_{\rm b}$ decreases in the dwarf nova V1504\,Cyg except the outburst maximum, it increases in the nova-like MV\,Lyr during the transition from optical high to low state. This suggests a different physical origin, or different disc evolution in the two different sub-classes of cataclysmic variables.}
{}


\maketitle
\nolinenumbers

\section{Introduction}
\label{introduction}

Cataclysmic variables (CVs) are interacting binaries powered by an accretion process with a white dwarf (WD) as a central compact object. The mass is transferred from a main sequence companion via Roche lobe overflow. If the WD is not magnetic (or is weakly magnetic), an accretion disc forms (see e.g. \citealt{warner1995} for a review). Such disc is geometrically thin where the ratio between disc scale height and distance from the center is much lower than one.

Based on the mass accretion rate $\dot{m}_{\rm acc}$ through the disc CVs are either in a high or a low optical state. These states are characterised by different ionisation of hydrogen. In the low state the hydrogen is recombined while it is ionised in the high optical state. Dwarf novae as a subclass of CVs alternate between these two states. This alternation is generated by viscous-thermal instability (\citealt{osaki1974,hoshi1979,meyer1981}). In the low state the disc is cold and $\dot{m}_{\rm acc}$ is low, while during the high state the disc is hot and brighter due to larger $\dot{m}_{\rm acc}$. The accretion disc is fully developed (almost) up to the WD in the high state, while it is truncated in the low state due to evaporation (e.g. \citealt{meyer1994}). This truncation explains the observed delays between optical, UV radiation and X-rays (see e.g. \citealt{schreiber2003}). Some CV systems spend the majority of time in the high optical state and experience occasional transitions to the low state. These so called nova-like (NL) systems have stabilised discs with high $\dot{m}_{\rm acc}$, and the transitions are probably caused by mass transfer rate fluctuations.

This viscous-thermal instability is well described by the disc instability model (DIM) summarised in \citet{lasota2001}. The basic idea is built on the filling of the disc during quiescence. The surface density $\Sigma$ rises in the whole disc until it reaches a critical value at some radius. Hydrogen begins to ionise at that location, the temperature rises sharply, and a heating front forms and propagates through the accretion disc. Throughout the disc, $\Sigma$, temperature, luminosity and accretion rate increase. This is the outburst stage. The disc begins to empty because the accretion rate is higher than the mass transfer rate from the secondary, and as a consequence $\Sigma$ decreases everywhere. In the outer regions, $\Sigma$ again reaches the critical value. At this location hydrogen begins to recombine, and a cooling front forms and propagates inward. This leaves behind, once again, a cool disc in quiescence with slow accretion, and the disc starts filling again. Simulations of the DIM reproduce the majority of DNe outburst characteristics like UV delay, X-ray radiation, different width of optical outbursts, etc. The most recent update of the DIM by \citet{kimura2026} includes also evaporation (see e.g. \citealt{meyer1994}) of the central disc yielding truncation with variable inner disc radius. Such evaporation forms a central geometrically thick optically thin accretion flow.

Typical manifestation of the accretion process is fast stochastic variability called flickering. Such variability has the shape of red noise with characteristic frequencies in the form of a break or Lorentzian (\citealt{scaringi2012a,dobrotka2016}) in the corresponding power density spectrum (PDS). These characteristic frequencies represent time scales of physical processes generating the variability. Thanks to instruments like \kepler\ spacecraft we know that PDSs of CVs have multicomponent character where various characteristic frequencies were detected. The best  studied systems using \kepler\ data are MV\,Lyr (\citealt{scaringi2012a}), V1504\,Cyg (\citealt{dobrotka2015}) and V344\,Lyr (\citealt{dobrotka2016}).

The two DNe V1504\,Cyg and V344\,Lyr exhibit very similar behaviour. Both objects belong to the subgroup of SU UMa systems that exhibit regular DN outbursts but also larger and less frequent superoutbursts, most probably explained by the DIM coupled with the tidal instability (\citealt{osaki1989}). In this model the disc expands during a series of regular outbursts until it reaches the 3:1 resonance radius. The disc then becomes eccentric and precesses, and the resulting tidal dissipation drains angular momentum and keeps the disc hot, which triggers and sustains the superoutburst. Alternatively, an enhanced mass-transfer model (\citealt{smak1991}) or a pure thermal instability model (\citealt{cannizzo2010}) can be the cause of superoutbursts. Thanks to \kepler\ data \citet{dobrotka2015} and \citet{dobrotka2016} divided the light curves of V1504\,Cyg and V344\,Lyr into quiescence and outburst. The PDSs show a clear break frequency $f_{\rm b}$ close to log($f$/Hz) = -3 during outburst, but it is absent in quiescence. It was first interpreted that the break at log($f_{\rm b}$/Hz) = -3 in V1504\,Cyg moves to lower values of approximately log($f_{\rm b}$/Hz) = -3.4 when transiting from outburst to quiescence. However, a more detailed analysis using both DNe showed that the break at log($f_{\rm b}$/Hz) = -3.4 remains present also during the outburst. Therefore, the dominant feature at log($f_{\rm b}$/Hz) = -3 is not changing its value during state transition, but it disappears instead.

This disappearance of the feature is very similar to the $f_{\rm b}$ evolution of the nova-like MV Lyr (\citealt{dobrotka2020}). Nova-like systems spend the majority of time in a high optical state and experience transitions to a low state equivalent to the quiescence of a dwarf nova (see e.g. \citealt{warner1995} for a review). However, the dominant $f_{\rm b}$ at log($f$/Hz) = -3 is not simply disappearing during the state transition, but its frequency smoothly increases with decreasing amplitude. At the quiescence the $f_{\rm b}$ is not detected. After MV\,Lyr returns to its high optical state, the $f_{\rm b}$ at log($f$/Hz) = -3 is again clear and dominant.

The case of MV\,Lyr is specific, because based on the fast variability study \citet{scaringi2014} proposed a sandwich model, where inner parts of the standard geometrically thin disc are surrounded by geometrically thick and optically thin disc (hot corona) radiating in X-rays. These X-rays are subsequently reprocessed into optical radiation. However, even if the time scales of the fast variability and its behaviour during the transition from high to low state (\citealt{dobrotka2020}) support this scenario, energetically the reprocessing is problematic because there is not enough X-ray power to generate the observed optical radiation (\citealt{dobrotka2020}).

An alternative method to study the PDS features was proposed by \citet{negoro1994}. The authors superposed many flares from the \ginga\ light curve of the X-ray binary Cyg\,X-1. Such averaged flare (AFP) method results in a mean profile of the variability showing all stable features. Such an AFP in Cyg\,X-1 shows a dominant central spike and two side-lobes on both sides of the spike (\citealt{negoro2001}). Characteristic fitted frequencies of these substructures have equivalent $f_{\rm b}$ in the corresponding PDS. A very similar AFP was found by \citet{sasada2017} using \kepler\ data of the blazar W2R\,1926+42 but on a much longer time scale. The third object showing such a multicomponent AFP with a central spike and two side-lobes is MV\,Lyr (\citealt{dobrotka2019}) with a time scale between the X-ray binary and the blazar. The advantage of the method is based on direct visualisation of PDS features in time domain. If those features have a similar frequency, they can blend in a standard PDS. Therefore, features indistinguishable in a PDS can be directly seen in AFP.

In this paper we present re-analysis of the \kepler\ data of V1504\,Cyg and we study the $f_{\rm b}$ evolution during state transition. \citet{dobrotka2015} and \citet{dobrotka2016} focused their study only on the outburst maximum and quiescence. Thanks to very good S/N ratio of V1504\,Cyg \kepler\ data we performed the same detailed analysis as \citet{dobrotka2020} for MV\,Lyr and we follow smooth $f_{\rm b}$ evolution using PDS and AFP techniques. In order to search for $f_{\rm b}$ source we combine our measurements with DIM modelling. In Section~\ref{data} we describe how we divided the outburst light curves, in Sections~\ref{pds_analysis} and \ref{afp_analysis} we describe the $f_{\rm b}$ measurements and the Section~\ref{simulations} describes the simulations. All findings are discussed in Section~\ref{discussion}.

\section{Data}
\label{data}

For our analysis we chose the same data (KIC number 7446357) as studied in \citet{dobrotka2015}. It is one of the highest quality light curves of a CV taken by the \kepler\ spacecraft (\citealt{borucki2010}). \kepler\ carried a 0.95\,m Schmidt telescope with a photometer of 42 CCDs, covering about 105 square degrees in the constellations Cygnus and Lyra. It observed in a single broad band of approximately 420-900\,nm. Targets were observed in long cadence (29.4\,min) or short cadence (58.85\,s) mode. The mission delivered almost four years of nearly continuous photometry, and the data are publicly available through the Mikulski Archive for Space Telescopes (MAST)\footnote{\url{https://archive.stsci.edu/}}.

\begin{figure}
\resizebox{\hsize}{!}{\includegraphics[angle=0]{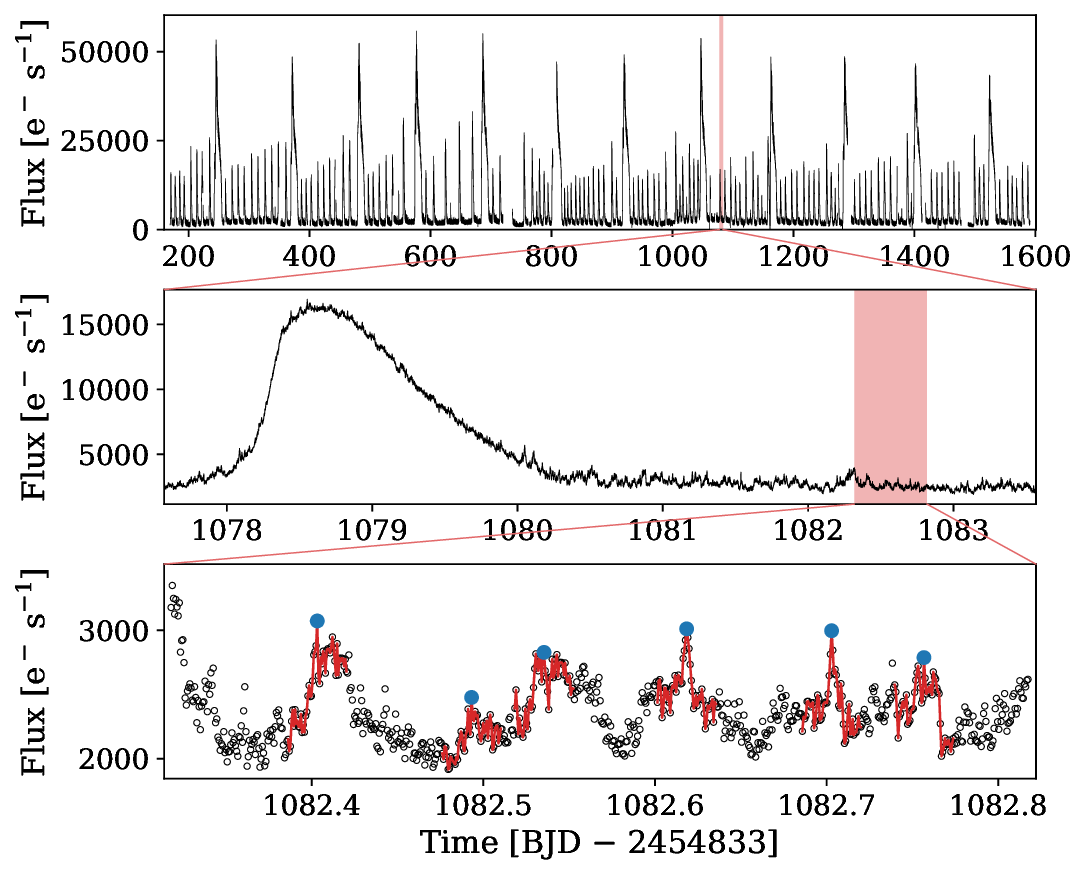}}
\caption{\kepler\ light curve of V1504\,Cyg. Upper panel - the whole light curve. Middle panel - a zoom showing a regular outburst. Lower panel - examples of selected flare peaks and complete flares.}
\label{lc_flare_example}
\end{figure}

The light curve has a duration of about 1400\,days, was obtained in short-cadence mode and consists of 13 supercycles (Fig.~\ref{lc_flare_example}). We focused our study on regular outbursts which we identified using the {\tt scipy} python library and the {\tt find\_peaks} function\footnote{\url{https://docs.scipy.org/doc/scipy/reference/generated/scipy.signal.find_peaks.html}}, and took data below 34000 counts only. Real peaks are defined using a prominence parameter. This parameter takes into account the height of the peak but also its surrounding. This is a big advantage, because too short quiescence stage before or after an outburst reduces the prominence value. This allows to select only well defined outbursts with quiescence intervals long enough for our study. We empirically set up this parameter value to 10000 and the resulting number of outbursts is 112.

\begin{figure}
\resizebox{\hsize}{!}{\includegraphics[angle=-90]{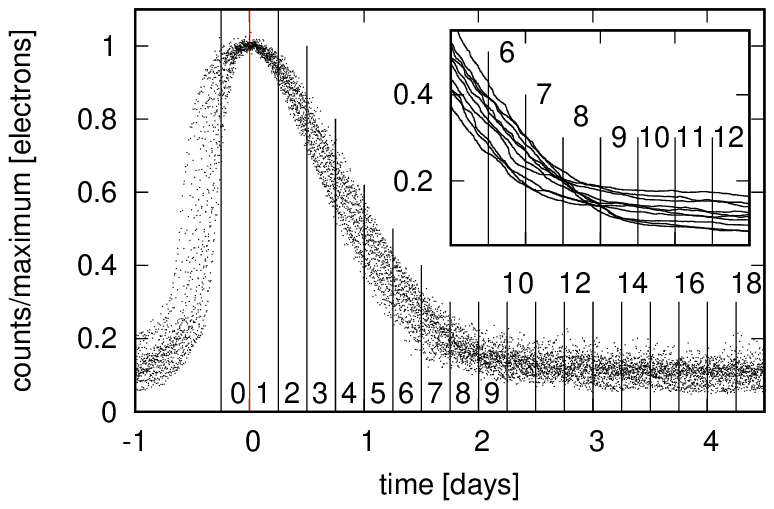}}
\caption{Superposed regular outbursts with division into intervals (vertical lines) representing individual outburst stages. These stages are labeled from 0 to 18. Every 10$^{\rm th}$ light curve point, only first 20 outbursts and every second label is shown above 10 for clarity of the figure. Red line represents the aligned maxima of the outbursts. The inset panel shows enlarged detail of the region where decline merge into quiescence. The data in the inset panel are smoothed using the running median (window size of 1000 points), and only first ten outbursts are shown for clarity.}
\label{lc_outb_aligned}
\end{figure}

We first identified all outburst peaks. The easiest way would be to find a light curve maximum. But the light curve exhibits strong flickering activity and flickering flare maxima can dominate over the outburst behaviour and can lead to wrong outburst maximum identification. Therefore, we first smoothed the light curve using the running median with a window size of 200 points. Such window has a duration of about 0.14\,d which is larger than typical flickering variations (bottom panel of Fig.~\ref{lc_flare_example}). Using this smoothed light curve we identified the outburst maximum. Subsequently, we divided every outburst into 0.25\,day long intervals with regard to the outburst maximum (Fig.~\ref{lc_outb_aligned}). We selected only one interval before the maximum (label 0 in Fig.~\ref{lc_outb_aligned}). We did not go further because the rising part of the outburst is too steep and the long-term trend dominates over any fast variability. We then selected 18 intervals\footnote{Higher number of intervals (19 or 20) already extended to the subsequent outburst in several cases. This would result in combining quiescent intervals with outburst rise.} after the maximum representing the decline from the outburst and long enough portion of the quiescence.

These selected intervals represent different stages of the outburst (labels in Fig.~\ref{lc_outb_aligned}). We made the same selection for all regular outbursts, and for the analysis we use individual intervals from the same stage.

Different durations of individual outbursts can result in incorrect combinations of intervals. We are, however, interested in three reference stages: the top of the outburst, the decline and the quiescence. The outburst maximum is used as the time reference and is well defined then. The decline and quiescence are well defined except for a small region close to the end of the outburst, where quiescence starts. Intervals with residuals of the decline from outburst (labels from 7 or 8 in Fig.~\ref{lc_outb_aligned}) can be accidentally combined with intervals already in quiescence (labels 9 or 10 in Fig.~\ref{lc_outb_aligned}). Fig.~\ref{lc_outb_aligned} compares the first 20 regular outbursts. There is an obvious scatter between individual outbursts, but there is no significant offset between them. However, the inset panel shows an enlarged detail of ten smoothed light curves where such offset is already noticeable. Since the peaks of the outbursts are the reference, and are the most important, we should take intervals 7 to 10 with caution. All other intervals should represent more or less the same stages of the outburst evolution.

Finally, before any analysis, the light curve subsamples were detrended. This is needed mainly for AFP. During the decline from the outburst the flares lie on different slopes, and without detrending the rising branch of a flare would systematically start at a slightly higher flux than the one at which the declining branch of a flare ends. Different slopes result in different vertical differences between the start and end of a flare, which can affect fitted parameters such as the amplitude. Due to the different shape or curvature of the overall trend, we used a quadratic function for intervals 0 and 1, while a linear trend was used for the rest. All other short-term trends like seen in the bottom panel of Fig.~\ref{lc_flare_example} are averaged do to random position of flares.

\section{PDS analysis}
\label{pds_analysis}

To estimate the PDS we used Bartlett's method. With this method the light curve is usually divided into several subsamples with the same duration, and these subsamples are used for calculation of mean periodogram. With our data we did not divide the light curve into subsamples, but as subsamples we used individual outburst intervals, i.e. for PDS of the $n$-th interval we used all $n$-th intervals from all selected outbursts. Every interval is used for periodogram calculation using the Lomb-Scargle algorithm\footnote{We used python's package {\tt Astropy} (\citealt{astropy_collaboration2013,astropy_collaboration2018,astropy_collaboration2022}).} (\citealt{scargle1982}). We first transformed all periodograms (power\footnote{We used power normalized by the total variance according to \citet{horne1986}.} $p$ as a function of frequency $f$) into log-log space. The PDS is a smoothed version of standard periodograms using averaging, and averaging of log($p$) instead of $p$ is recommended by \citet{papadakis1993}. Averaging $p$ yields a strongly non-Gaussian distribution, and this is inappropriate for least-squares fits, while averaging log($p$) requires 2–3 times less smoothing to obtain a distribution close to Gaussian. As a second step we re-binned the whole log($f$) interval of the PDS with a constant frequency step of 0.1\,dex. Subsequently, we averaged all log($p$) points within each frequency bin. The result is the PDS estimate. As lower PDS end we used log($f$/Hz) = -4.33 defined by the light curve interval duration of 0.25\,d, but to avoid the orbital period we used log($f$/Hz) = -3.7 as lower PDS end. Upper end is defined by the Nyquist frequency.

We focused our study on fully covered regular outbursts. Since \kepler\ data contains gaps, we selected only those outbursts where none of the 19 outburst intervals was missing due to gaps. Out of 112 outbursts, 91 satisfied this condition. Another condition concerns the duration of the light curve subsamples. They must have equal length or at least very similar. Very small gaps can generate some fluctuations of the duration, but if the gap is large and shortens the subsample considerably, it must be excluded. In the pre-selected 91 outbursts one interval was considerably shorter than 0.25\,d (0.14\,d). We excluded also this outburst from the PDS analysis. Using these criteria we have the same number of light curve subsamples with the same (or very similar) duration for mean PDS calculation for every outburst interval.

\begin{figure}
\resizebox{\hsize}{!}{\includegraphics[angle=-90]{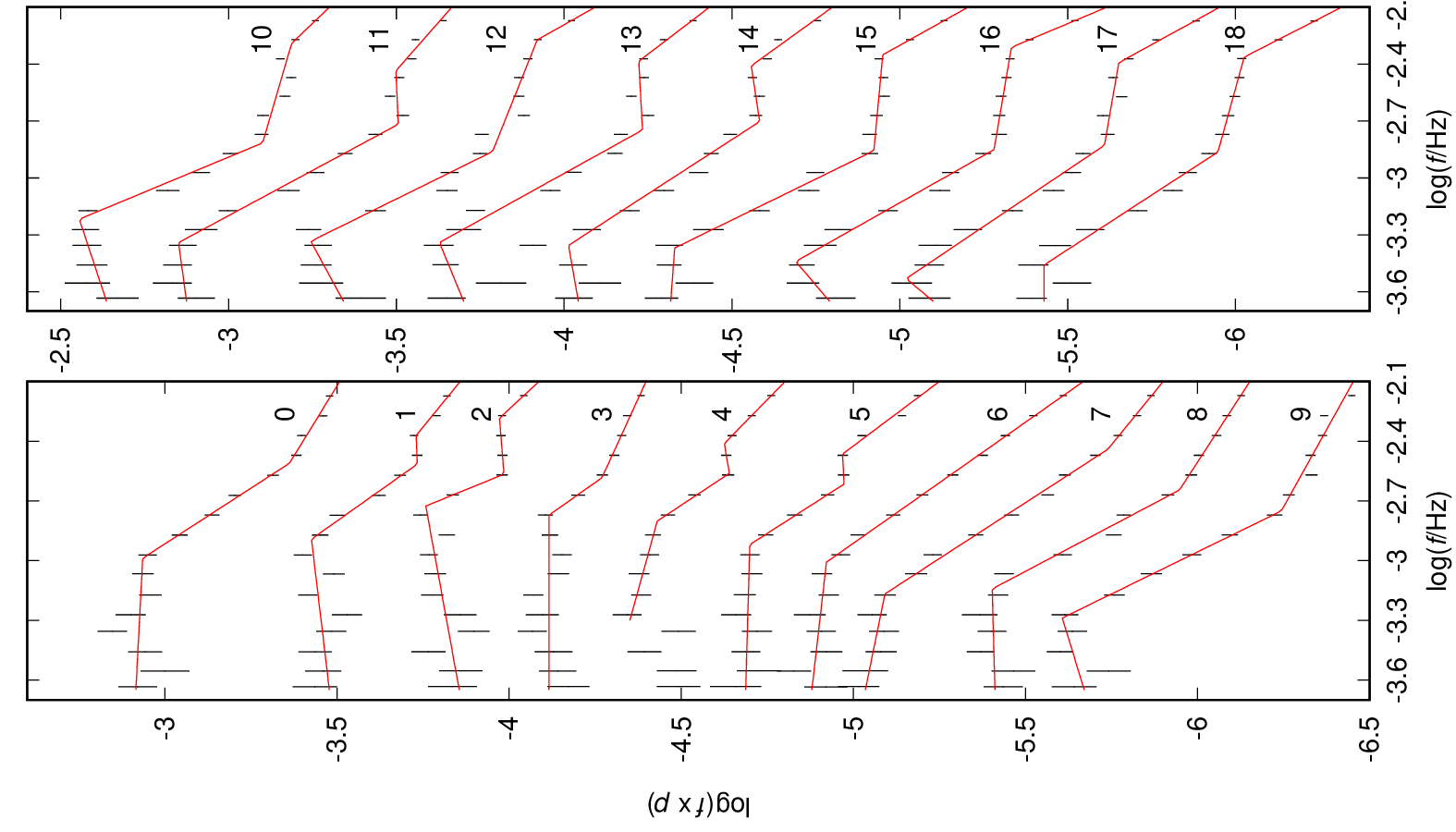}}
\caption{PDSs (black lines as error bars) with broken power law fits (red lines) for individual outbursts intervals (labels) from Fig.~\ref{lc_outb_aligned}.}
\label{pdss}
\end{figure}

Finally, we fitted the resulting PDSs with a broken power law model using the {\small GNUPLOT}\footnote{\url{http://www.gnuplot.info/}} software. Since we were fitting in log-log space, we used a combination of linear functions and we derived break frequencies $f_{\rm b}$ in log values yielding asymmetrical errors. We focused on $f_{\rm b}$ close to log($f$/Hz) = -3 measured by \citet{dobrotka2015} and \citet{dobrotka2016}. All resulting PDSs with corresponding fits are shown in Fig.~\ref{pdss}, and derived $f_{\rm b}$ and $\chi^{2}_{\rm red}$ are listed in Table~\ref{fit_param}.
\begin{table*}
\caption{List of fitted parameters for individual outburst intervals for both PDS and AFP analysis.}
\begin{center}
\begin{tabular}{lccccccc}
\hline
\hline
& \multicolumn{2}{c}{PDS} & \multicolumn{4}{c}{AFP}\\
\cmidrule(lr){2-3}\cmidrule(lr){4-8}
int. & $f_{\rm b}$ & $\chi^{2}_{\rm red}$ & $f_{\rm r}$& $\chi^{2}_{\rm red}$ & $f_{\rm d}$ & $\chi^{2}_{\rm red}$ & nr. flares\\
 & (mHz) & & (mHz) & & (mHz) &\\
\hline
0 & $1.028^{+0.100}_{-0.091}$ & 0.98 & $0.598 \pm 0.025$ & 0.10& $0.729 \pm 0.054$ & 0.49 & 365\\
1 & $1.282^{+0.373}_{-0.289}$ & 1.63 & $0.727 \pm 0.064$ & 0.20 & $1.157 \pm 0.108$ & 0.57 & 386\\
2 & $1.880^{+0.117}_{-0.110}$ & 1.42 & $1.000 \pm 0.124$ & 0.43 & $1.041 \pm 0.151$ & 0.84 & 387\\
3 & $1.695^{+0.152}_{-0.139}$ & 0.88 & $0.853 \pm 0.142$ & 0.43 & $1.191 \pm 0.147$ & 0.82 & 380\\
4 & $1.581^{+0.067}_{-0.065}$ & 0.16 & $0.698 \pm 0.146$ & 0.39 & $1.390 \pm 0.244$ & 0.96 & 377\\
5 & $1.203^{+0.114}_{-0.104}$ & 0.98 & $0.594 \pm 0.084$ & 0.36 & $0.801 \pm 0.116$ & 1.23 & 383\\
6 & $0.982^{+0.061}_{-0.058}$ & 0.46 & $0.522 \pm 0.053$ & 0.32 & $1.234 \pm 0.090$ & 0.30 & 375\\
7 & $0.681^{+0.061}_{-0.056}$ & 0.71 & $0.507 \pm 0.014$ & 0.24 & $0.802 \pm 0.027$ & 0.21 & 373\\
8 & $0.721^{+0.072}_{-0.065}$ & 1.48 & $0.493 \pm 0.013$ & 0.32 & $0.588 \pm 0.017$ & 0.18 & 364\\
9 & $0.515^{+0.067}_{-0.059}$ & 1.64 & $0.372 \pm 0.022$ & 0.49 & $0.441 \pm 0.043$ & 0.47 & 369\\
10 & $0.606^{+0.071}_{-0.063}$ & 2.19 & $0.348 \pm 0.019$ & 0.55 & $0.582 \pm 0.015$ & 0.10 & 376\\
11 & $0.457^{+0.061}_{-0.054}$ & 1.64 & $0.324 \pm 0.023$ & 1.04 & $0.471 \pm 0.013$ & 0.16 & 387\\
12 & $0.464^{+0.083}_{-0.070}$ & 4.09 & $0.309 \pm 0.024$ & 1.46 & $0.506 \pm 0.018$ & 0.24 & 380\\
13 & $0.457^{+0.082}_{-0.070}$ & 3.29 & $0.404 \pm 0.038$ & 1.15 & $0.492 \pm 0.018$ & 0.44 & 355\\
14 & $0.441^{+0.171}_{-0.123}$ & 3.18 & $0.338 \pm 0.032$ & 0.68 & $0.464 \pm 0.015$ & 0.16 & 365\\
15 & $0.428^{+0.074}_{-0.063}$ & 1.32 & $0.417 \pm 0.042$ & 1.18 & $0.404 \pm 0.012$ & 0.18 & 353\\
16 & $0.363^{+0.026}_{-0.024}$ & 0.70 & $0.358 \pm 0.023$ & 0.97 & $0.415 \pm 0.016$ & 0.36 & 338\\
17 & $0.295^{+0.053}_{-0.045}$ & 1.58 & $0.395 \pm 0.050$ & 1.04 & $0.416 \pm 0.018$ & 0.61 & 355\\
18 & $0.348^{+0.170}_{-0.114}$ & 1.16 & $0.434 \pm 0.058$ & 1.45 & $0.389 \pm 0.016$ & 0.29 & 340\\
\hline
\end{tabular}
\end{center}
\label{fit_param}
\end{table*}

\begin{figure}
\resizebox{\hsize}{!}{\includegraphics[angle=-90]{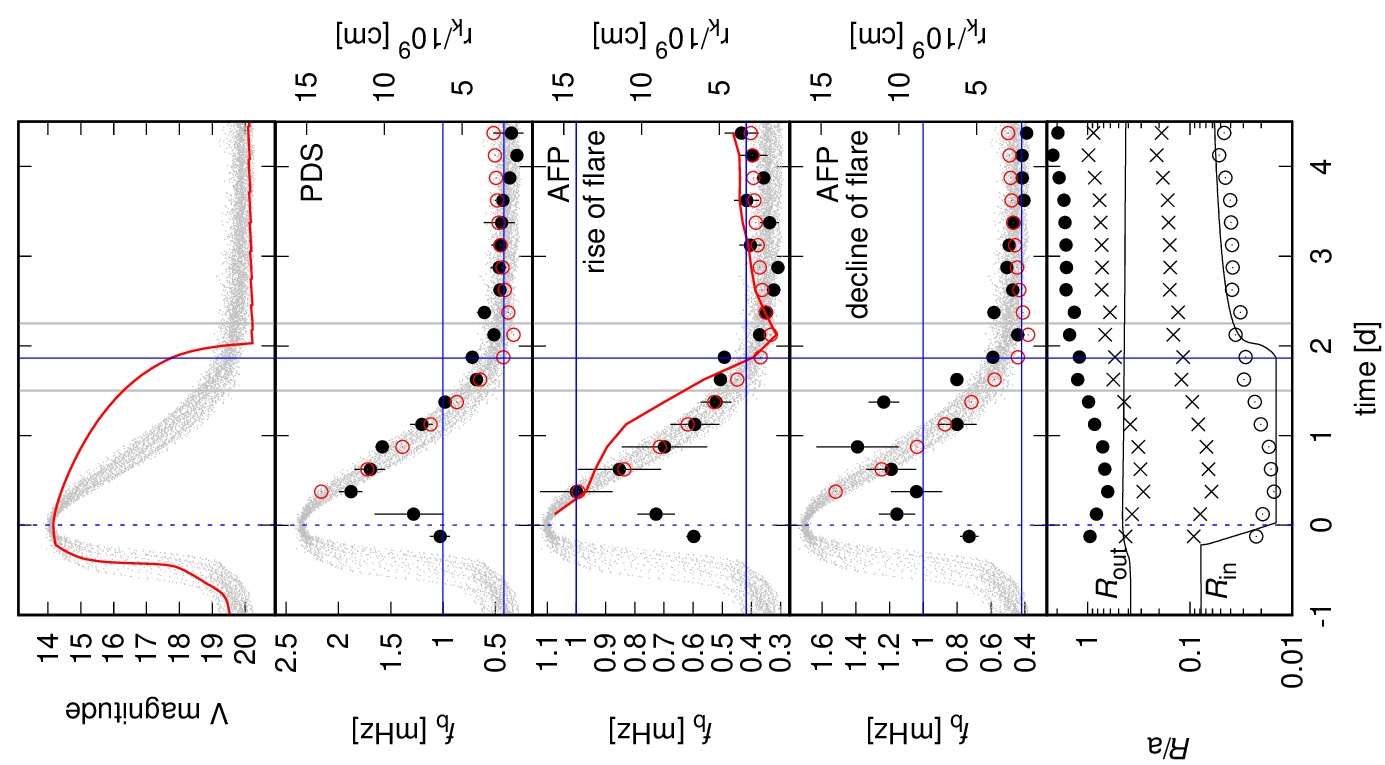}}
\caption{Outburst evolution. Top panel - outbursts (black dots) from Fig.~\ref{lc_outb_aligned} compared to simulation (red line). Three subsequent panels - evolution of $f_{\rm b}$ (black points) measured from PDSs and AFPs, and distance $r_{\rm k}$ (red circles) of the knee of the cooling front or inner disc edge after evaporation from simulations. The red line in the third panel represents $\Sigma$ evolution vertically adjusted for comparison with $f_{\rm b}$ evolution. Bottom panel - $f_{\rm b}$ from PDSs transformed to distance from the center assuming dynamical (solid points), thermal (crosses, upper with $\alpha = 0.3$, lower with $\alpha = 0.03$) and viscous (open circles) processes together with $R_{\rm in}$ and $R_{\rm out}$ from simulations. Vertical gray lines represent outburst intervals 7 and 10 where different outburst duration can play a role (see Section~\ref{data}). Vertical blue dashed and solid lines represent outburst maximum and start of $R_{\rm in}$ rise, respectively. Horizontal blue lines represent $f_{\rm b}$ in quiescence and maximum of the outburst from \citet{dobrotka2015}.}
\label{frekv_vs_outb}
\end{figure}

Second panel of Fig.~\ref{frekv_vs_outb} shows the evolution of $f_{\rm b}$ in time. The outbursts from Fig.~\ref{lc_outb_aligned} were vertically adjusted and added for comparison. Clearly, the $f_{\rm b}$ follows the outburst decline since interval 3.

\section{AFP analysis}
\label{afp_analysis}

Since the PDSs are complex, it is still possible that we are fitting artifacts and noisy structures, or that some features are wrongly fitted. Mainly the two first $f_{\rm b}$ points in Fig.~\ref{frekv_vs_outb}, from outburst intervals 0 and 1, are suspicious because they do not follow the outburst evolution as all the other $f_{\rm b}$ measurements do. Therefore, we searched for the characteristic frequencies using AFP as an independent method.

The AFP method visualises individual variability structures in a time domain, where a specific shape is seen. This is similar to a phased light curve of a periodic phenomenon. As demonstrated by (\citealt{negoro2001}) on \ginga\ data of Cyg\,X-1, these structures correspond to individual structures in standard PDS. \citet{dobrotka2019} performed several reality tests on \kepler\ data of CV system MV\,Lyr, and showed that all structures detected in AFP are also present in autocorrelation function (ACF). Moreover, various structures of a time series with the same or a similar characteristic frequency can blend together and form a single PDS feature. These are distinguishable using ACF or AFP. However, ACF is a symmetric function where the time information does not distinguish between event before and after the flare peak. This is an advantage of AFP, but it is more data-demanding.

The idea of AFP is based on the simple concept that, for example, an accretion inhomogeneity forms and propagates through an accretion substructure. Such inhomogeneity generates a typical flare profile. Many subsequent inhomogeneities generate many flares. If the accretion substructure does not change, the flare profile is also the same. A single flare is not enough for analysis of the profile, because usually all faint features are hidden in the noise or in the superposed adjacent flares. The summation and averaging of individual flares smooth out all contamination and only the original structures remain\footnote{It is important not to confuse the method with shot noise process where individual flares are summed to get a simulated light curve. Such process is additive which is not consistent with observations. The summation and averaging of many flares in our method is done for smoothing, not for light curve construction.}.

The calculation of AFP has three steps. We first need to identify all flares. For this purpose we used the same python library and function as we used for identification of the regular outbursts in Section~\ref{data}. Real peaks are defined using prominence parameter which we empirically set up to 300. This allows us to exclude randomly deviated points due to Poisson noise, or low confident fluctuations consisting of only few data points, and only well defined flares were selected.

The flare extension $N_{\rm ptsext}$ definition is a second step. We used $N_{\rm ptsext} = 25$ points to the left and to the right from the peak. If two flare maxima are closer than $N_{\rm ptsext}$ we excluded them both in order to avoid using part of the flare as a declining branch of one flare and as a rising branch of another flare. With this condition we used only isolated flares. $N_{\rm ptsext} = 25$ results in flare time extension of approximately 3000\,s. Examples of such flares are depicted in Fig.~\ref{lc_flare_example}.

As the last step all flares are aligned having common peaks. Subsequently we divided the time axis of the superposed flares into 100 equally spaced bins on both sides from the peak. All data within each bin were averaged, and the resulting averaged flux minimum value we subtracted from all averaged points.

Finally, we need to exclude one selection effect affecting the resulting AFPs. The method first searches for a peak being the point with highest flux. Such point is scattered due to Poisson noise as every other point, and such local maximum can be a result of such a noise. This selection effect results in systematically deviated flare peaks. \citet{dobrotka2024} studied this effect, and the authors show that a fake central spike is a result of the selection effect. In order to avoid any complication we excluded the central point (peak) of the AFP from any subsequent analysis like in \citet{dobrotka2024}.

Since PDS method requires subsamples with (almost) equal duration, the AFP method is more flexible. For PDS we prefer and we can assure the same number of light curve subsamples per mean PDS, but for AFP method the number of flares per light curve subsample is inherently variable. Moreover, even a short light curve subsample is useful with at least few flares, therefore the AFP method does not require a specific subsample duration. Therefore we took all outbursts for our study. The only condition is that the gap can not include the outburst peak, otherwise we would not be able to identify the maximum. This happened in only 4 cases.

\begin{figure}
\resizebox{\hsize}{!}{\includegraphics[angle=-90]{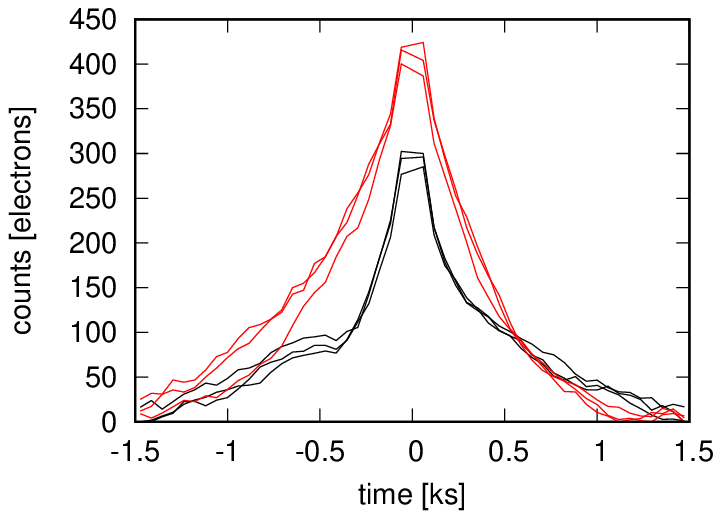}}
\caption{Examples of AFPs from subsamples 1,2,3 (black lines), 16,17 and 18 (red lines).}
\label{flare_profiles_3_3}
\end{figure}

Fig.~\ref{flare_profiles_3_3} shows AFPs from subsamples 1,2,3 and 16,17 and 18. Those are three adjacent examples from the beginning of the decline from an outburst, and three last subsamples during the quiescence. It is clear that both triplets are very different, but all AFPs within every triplet are very similar. All fine structures like linear rise suddenly changing into steep rise and subsequent more or less exponential decline are present in all three AFPs from subsamples 1,2 and 3. Therefore, all mentioned structures are robust and are not a result of any random process of noise. These are real structures representing the characteristics of the fast variability.

\begin{figure}
\resizebox{\hsize}{!}{\includegraphics[angle=-90]{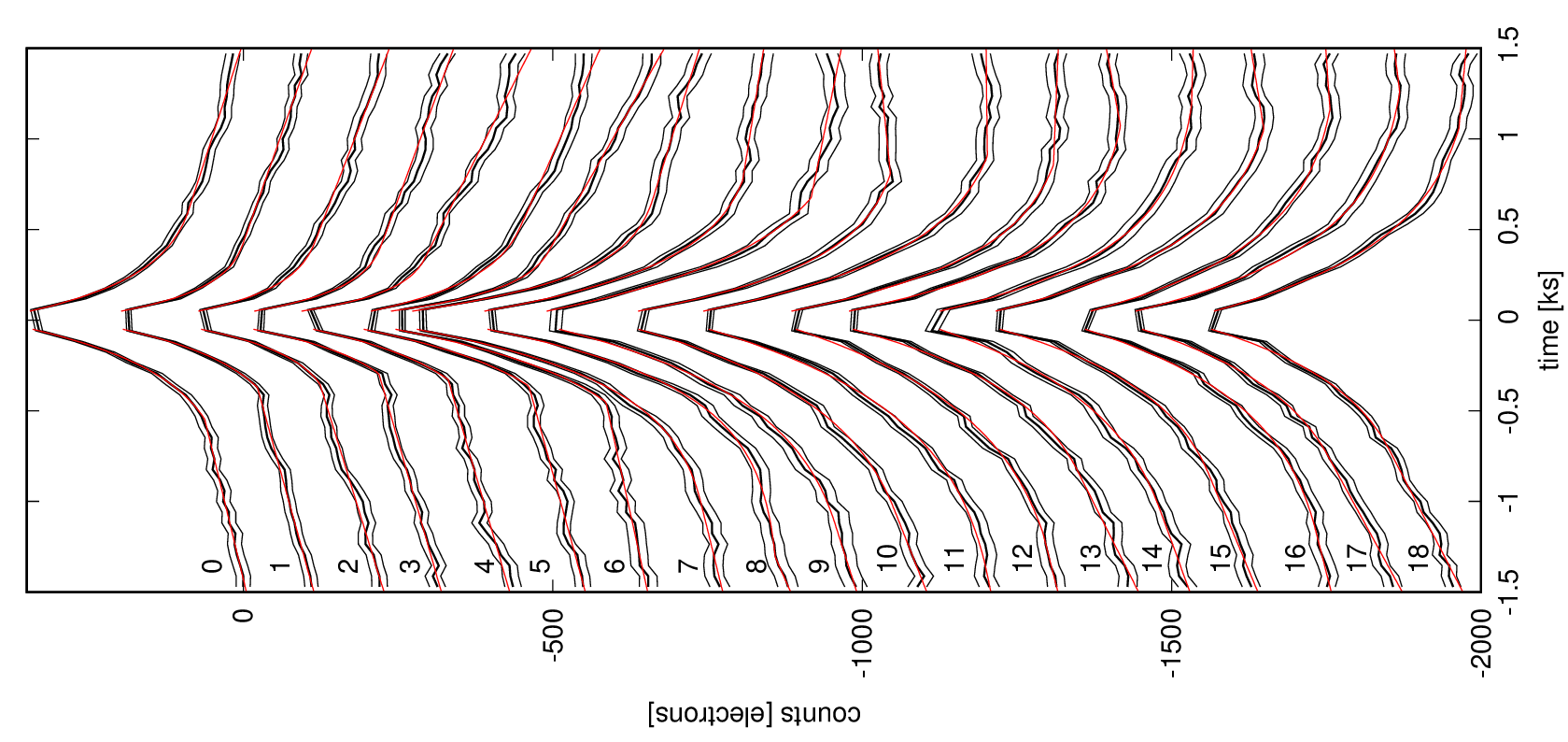}}
\caption{All AFPs (thick black lines) with fits (red lines) for all outburst intervals (labels). Thin black lines represent the error (standard error of the mean) interval of the AFPs. The AFPs are vertically offset by 110.}
\label{flare_profiles}
\end{figure}

\citet{dobrotka2019} fitted the AFPs with an exponential function. But the AFPs in Fig.~\ref{flare_profiles_3_3} have more complicated shape. As already mentioned the rise is first linear and the slope suddenly changes. The decline is also similar with a linear end. Therefore, we fitted all 19 AFPs with a linear function followed by exponential before the peak, and exponential followed by a linear function after the peak. The exponential functions (for rise and decline) describing the counts $\psi$ (vertically offset by $\psi_0$)
\begin{equation}
\begin{array}{ll}
\psi = \psi_0 + A_{\rm r}\,e^{t/T_{\rm r}} \left( {\rm for}\,\tau_{\rm r} < t < 0 \right),\\
\psi = \psi_0 + A_{\rm d}\,e^{-t/T_{\rm d}} \left( {\rm for}\,0 < t < \tau_{\rm d} \right)
\end{array}
\end{equation}
have two amplitudes $A_{\rm r}$, $A_{\rm d}$ and time terms $T_{\rm r}$, $T_{\rm d}$. Following \citet{negoro2001} these time terms represent the knees or breaks frequencies in PDS of $f_{\rm r,d} = 1/(2 \pi T_{\rm r,d}$). These two time terms $T_{\rm r}$ and $T_{\rm d}$ together with the points of change between linear and exponential functions $\tau_{\rm r}$ and $\tau_{\rm d}$ were free parameters during the fitting process\footnote{We used the same {\small GNUPLOT} as for PDS.}. All AFPs with corresponding fits are displayed in Fig.~\ref{flare_profiles}, and the fitted parameters are listed in Table~\ref{fit_param}.

The fitted values of $f_{\rm r}$ and $f_{\rm d}$ are summarised in Table ~\ref{fit_param} with corresponding $\chi^{2}_{\rm red}$. The time evolution of the frequencies compared to the outburst shape is shown in Fig.~\ref{frekv_vs_outb}. The most important result is that the time evolution is very similar to the time evolution of $f_{\rm b}$ from PDS analysis. The two first measurements from outburst intervals 0 and 1 yield considerably lower values than interval 3 from which the time evolution follows the outburst evolution. This feature, first seen in the PDS, is therefore robust and is not an artifact. It is better seen in $f_{\rm r}$ rather than $f_{\rm d}$ due to larger data scatter of the latter. However, even though the evolution of $f_{\rm r}$ and $f_{\rm d}$ agrees with $f_{\rm b}$ the frequency values are not the same. The maximum $f_{\rm r}$ and $f_{\rm d}$ values are approximately 1.9 and 1.4 times lower than the maximum $f_{\rm b}$, respectively. Since PDS method is the most accepted for this kind of study, we use $f_{\rm b}$ values for further study.

\begin{figure}
\resizebox{\hsize}{!}{\includegraphics[angle=-90]{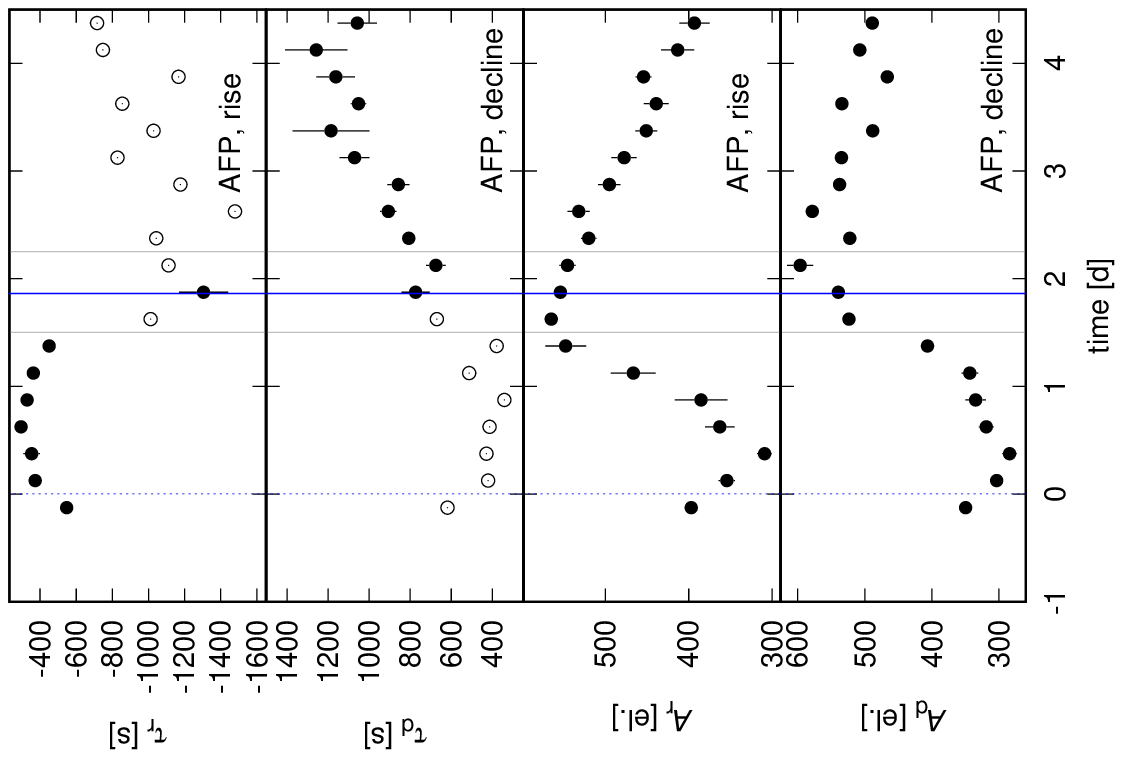}}
\caption{Evolution of $A_{\rm r}$, $A_{\rm d}$ and $\tau_{\rm r}$, $\tau_{\rm d}$ of AFPs. The vertical lines represents the same as in Fig.~\ref{frekv_vs_outb}. Black points are data with reasonable errors, open circles are data with absurdly large errors (larger than the value itself).}
\label{AFP_parameters}
\end{figure}

Evolution of other AFP characteristics is shown in Fig.~\ref{AFP_parameters}. Due to close location of $\tau_{\rm r}$ and $\tau_{\rm d}$ to the center of the profile, the fitting converged in several cases with absurdly large uncertainties. Those measurements should be taken with caution. The transition times $\tau_{\rm r}$ and $\tau_{\rm d}$ show potential trend change around day 2. It is better seen for $\tau_{\rm r}$ where decreasing trend changes to increasing. For $\tau_{\rm d}$ the values are either systematically rising or there is a plateau up to approximately day 2 and after the values rises. However, as mentioned, too large errors of several points do not allow a confident conclusion. Nevertheless, this change of the trend around day 2 is unambiguous for $A_{\rm r}$ and $A_{\rm d}$. There is a clear change of the flare amplitude from rising trend to decreasing.

\section{Simulations}
\label{simulations}

We performed one-dimensional numerical simulations of a time-dependent accretion disc for V1504\,Cyg. The method is the same as described in \citet{kimura2020} and \citet{kimura2026}. The numerical scheme is based on that developed by \citet{ichikawa1992} but with a slightly modified energy equation. In the model the total angular momentum of the entire disc is conserved, which allows us to treat time-dependent outer disc edges. \citet{kimura2023} and \citet{kimura2026} implemented, respectively, the heating associated with tidal truncation and time-dependent inner disc edge to the code developed by \citet{kimura2020}.

We calculated the time evolution of a geometrically thin and axisymmetric disc. The basic assumption in \citet{kimura2026} is that a geometrically thin disc lies in hydrostatic equilibrium. The one-zone approximation is adopted in the vertical direction, i.e., the physical quantities do not change in this direction and are the same as those at the mid-plane of the disc, where the surface density is defined as $\Sigma = \int_{-\infty}^{\infty} \rho dz = 2 \rho_{\rm c} H$. Here, $\rho_{\rm c}$ is the density at the mid-plane of the disc, and $H$ is the scale height (see Section 3 of \citealt{kimura2020}). We prepared 400 concentric annuli at maximum. The outer disc edge changes with time because of the conserved total angular momentum of the disc. It extends outwards at the onset of the outburst and gradually shrinks if the accretion rate decreases. The inner disc edge is also time-varying due to evaporation of the inner disc. The inner hole exists during quiescence and the inner edge rapidly extends down to the WD surface at the trigger of an outburst. The inner edge attaches to the WD surface for a while and departs from it if the accretion rate becomes lower. The applied binary parameters are summarized in Table \ref{table_parameters_simulations}.
\begin{table}
\caption{Summary of parameters used for simulations.}
\begin{center}
\begin{tabular}{lll}
\hline
\hline
Par. & value & References\\
\hline
$M_{\rm WD}$ & 0.8\,$M_{\odot}$ &\\
$q$ & 0.2 & \citet{osaki2013}\\
$P_{\rm orb}$ & 0.06955\,d & \citet{kato2012}\\
$R_{\rm tidal}$ & 0.457\,a & \citet{paczynski1977}\\
$R_{\rm WD}$ & 7$\times$10$^{8}$\,cm &\\
$R_{\rm LS}$ & 0.171\,a & \citet{hessman1990}\\
$\alpha_{\rm hot}$ & 0.3 &\\
$\alpha_{\rm cold}$ & 0.03 &\\
$\dot{M}_{\rm tr}$ & 10$^{16}$\,g\,s$^{-1}$ &\\
$dr_{\rm s}$ & 0.03\,a &\\
$c\omega$ & 0.4\,$s^{-1}$ &\\
$\dot{M}_{\rm base}$ & 10$^{15}$\,g\,s$^{-1}$ & \citet{meyer1994}\\
$\lambda$ & 0.25 & \citet{meyer1994}\\
\hline
\end{tabular}
\tablefoot{Explanation of individual parameters (from \citealt{kimura2026}): $M_{\rm WD}$ - estimated WD mass, $q = M_2 / M_1$ - mass ratio of the binary, $M_2$ - mass of the secondary star, $P_{\rm orb}$ - orbital period of the binary, $R_{\rm WD}$ - WD radius calculated from $M_{\rm WD}$ using \citet{nauenberg1972} formula, $R_{\rm tidal}$ - tidal truncation radius, $R_{\rm LS} = 0.0859\,q^{-0.426}\,a$ - circularisation radius named Lubow-Shu radius in \citet{kimura2026}, $a = 4.9 \times 10^{10}$\,cm - binary separation from Kepler's law using $M_{\rm WD}$, $q$ and $P_{\rm orb}$, $\alpha_{\rm hot}$ and $\alpha_{\rm cold}$ - viscosity parameter values in the hot and cold states, respectively, $\dot{M}_{\rm tr}$ - mass transfer rate from the secondary star, $dr_{\rm s}$ - width of the outermost disc part in which the gas from the secondary star is transferred, $c\omega$ - coefficient of the tidal torque in equation (7) of \citet{kimura2020}, $\dot{M}_{\rm base}$ - parameter characterizing the strength of evaporation, $\lambda$ - fraction of mass lost via coronal winds relative to the total mass supplied from the disc to the corona through evaporation.}
\end{center}
\label{table_parameters_simulations}
\end{table}

\begin{figure}
\resizebox{\hsize}{!}{\includegraphics[angle=0]{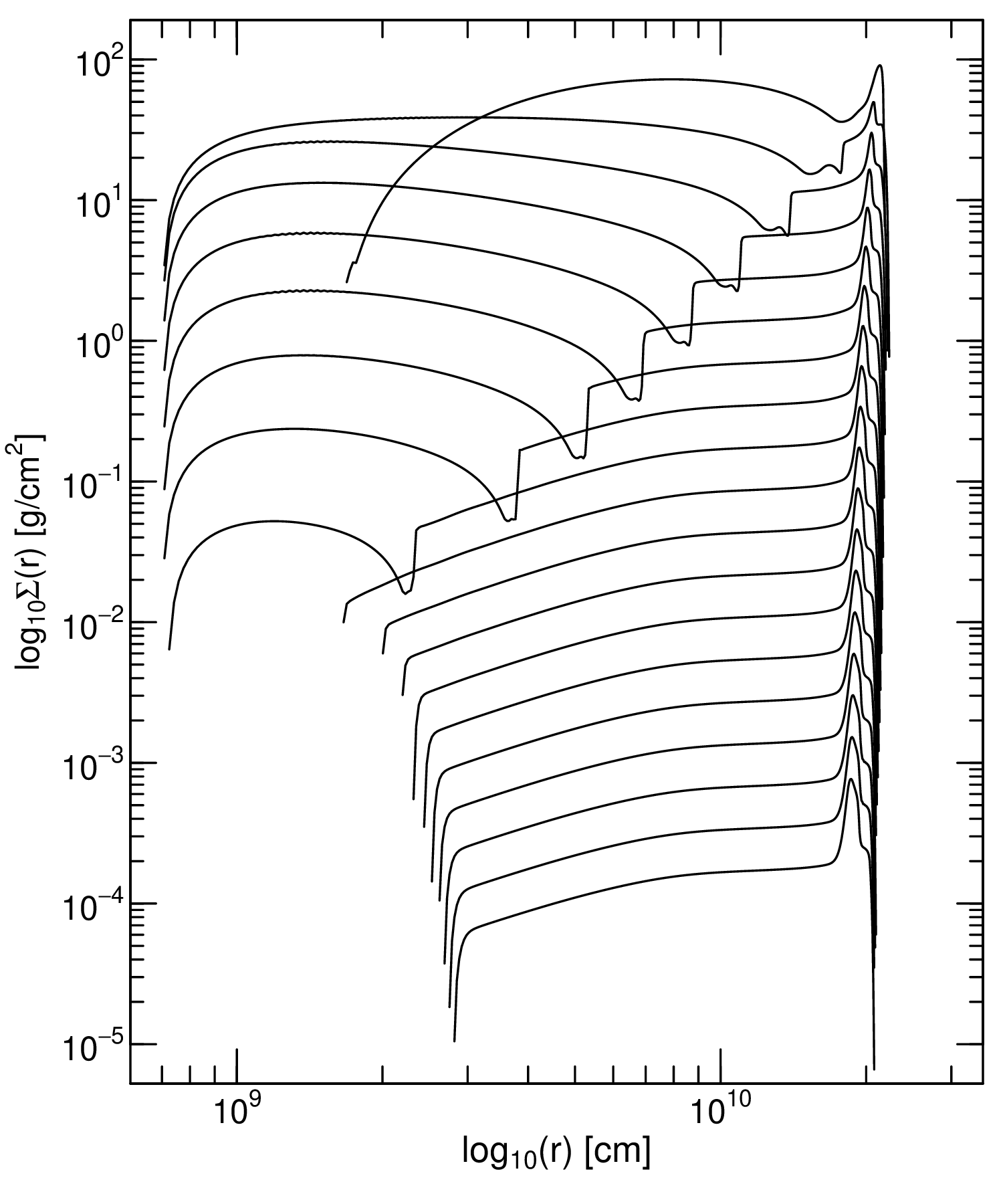}}
\caption{Simulated time evolution of surface density $\Sigma$ for individual light curve intervals from Fig.~\ref{lc_outb_aligned} (intervals 0 to 18, from top to bottom). Individual curves are vertically offset for clarity.}
\label{simul_1}
\end{figure}

Top panel of Fig.~\ref{frekv_vs_outb} compares the simulated and observed outbursts. More important are the inner $R_{\rm in}$ and outer $R_{\rm out}$ disc evolutions. Vertical blue line shows the moment where $R_{\rm in}$ starts to increase. $R_{\rm in}$ is stable from the maximum of the outburst till almost the end of the outburst. The cooling front starts at the outer disc edge at the outburst maximum. It propagates inwards, it takes time to reach the inner disc and once the inner disc edge is reached the disc starts to evaporate. As a result the disc starts to be truncated and $R_{\rm in}$ rises. Such disc evolution is shown as surface density $\Sigma$ vs distance from the center $r$ in Fig.~\ref{simul_1}.

Clearly, the simulated light curve in the top panel of Fig.~\ref{frekv_vs_outb} is deviated from the observed one during the decline from an outburst. This may have implications for the interpretation based on other simulated parameters. This will be discussed in Section~\ref{simulation_inconsistencies}.

\section{Discussion}
\label{discussion}

Fast variability in V1504\,Cyg using \kepler\ data was already studied by \citet{dobrotka2015}. The authors showed that $f_{\rm b}$ is different in outburst and quiescence. Their quiescent value of log($f_{\rm b}$/Hz) = -3.38 (0.4\,mHz) agrees well with what is measured in this work (Fig.~\ref{frekv_vs_outb}). However, the outburst value is more complicated. While \citet{dobrotka2015} measured log($f_{\rm b}$/Hz) = -3.00 (1\,mHz), we show an increase from log($f_{\rm b}$/Hz) = -3.00 to -2.72 (1.0 to 1.9\,mHz). The two works are not in contradiction, because \citet{dobrotka2015} studied only the outburst maximum around intervals 0 and 1. Our measurements in these two intervals confirm $f_{\rm b}$ between log($f$/Hz) = -2.90 and -3.00 (1.3 and 1.0\,mHz). Clearly, a study focused only on the outburst maximum is not enough to understand the whole and more complex behaviour.

The next study of the same topic was performed by \citet{dobrotka2016}. They expanded the study to V344\,Lyr and found the same fast variability characteristics. The authors proposed that the low frequency component log($f_{\rm b}$/Hz) = -3.38 (0.4\,mHz) in V1504\,Cyg is present in both the outburst and quiescence, while the high frequency PDS component log($f_{\rm b}$/Hz) = -3.00 (1\,mHz) is present during the outburst but disappears toward the quiescence. This conclusion is made again using only outburst maximum and not the whole outburst evolution. Is the PDS component log($f_{\rm b}$/Hz) = -3.00 (1\,mHz) just disappearing with the same $f_{\rm b}$ value or is there any gradual change? In this paper we show that $f_{\rm b}$ is smoothly evolving. It first rises from log($f_{\rm b}$/Hz) = -3.00 to -2.72 (1.0 to 1.9\,mHz) and subsequently it smoothly decreases to approximately -3.38 (0.4\,mHz; averaging last 8 points). The decrease from log($f_{\rm b}$/Hz) = -2.72 to -3.38 (1.9 to 0.4\,mHz) follows the outburst decline in optical. Therefore, the source of $f_{\rm b}$ should be associated with the outburst decline except the two first measurements from intervals 0 and 1.

In order to identify the source of $f_{\rm b}$ we investigated the time scales of the basic physical phenomena possibly acting in an accretion disc. All needed parameters are taken from Table~\ref{table_parameters_simulations}. We first assumed that $f_{\rm b}$ is proportional to the dynamical time scale defined as
\begin{equation}
t_{\rm dyn} = \left( \frac{r^3}{{\rm G}\,M_{\rm WD}} \right)^{0.5},
\end{equation}
where G is the gravitational constant. Using 1/$t_{\rm dyn}$ as $f_{\rm b}$ we derived distances $r$ and displayed them in the bottom panel of Fig.~\ref{frekv_vs_outb}. The frequency is localised outside the accretion disc; therefore it cannot explain the observed $f_{\rm b}$.

\begin{figure}
\resizebox{\hsize}{!}{\includegraphics[angle=0]{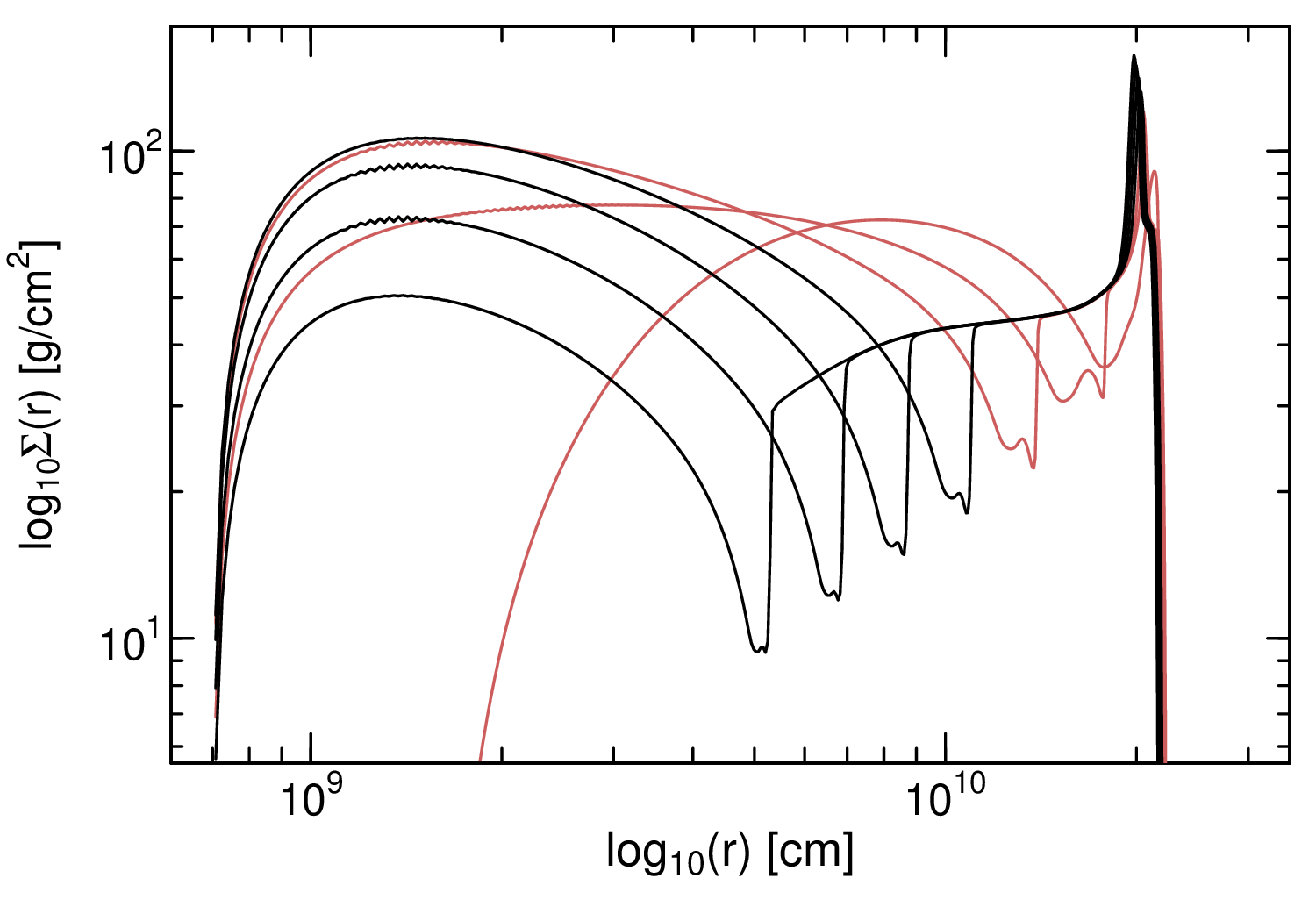}}
\caption{Simulated $\Sigma$ profiles for interval 0 to 6 without vertical offset. Black curves represent similar "settled down" profiles, while red curves are evolving profiles of a dynamic accretion disc.}
\label{simul_2}
\end{figure}

An alternative is thermal time scale defined as
\begin{equation}
t_{\rm th} = \frac{1}{\alpha} t_{\rm dyn}.
\end{equation}
Since this time scale depends on the parameter $\alpha$, we show two cases in the bottom panel of Fig.~\ref{frekv_vs_outb}. Upper crosses are for the hot disc with $\alpha = 0.3$, and lower crosses are for quiescence for $\alpha = 0.03$. Clearly, the high $\alpha$ solution is localised within the disc only close to the outburst maximum, while it exceeds the disc edge during decline, which could disqualify the thermal time scale as a solution. During the outburst decline the disc should change to a lower $\alpha$ regime, which places the source within the disc as a whole, leaving thermal time scale as a potential solution. The problem is identifying a source that is first localised close to the outer disc edge ($\alpha = 0.3$ solution) and later changes to the $\alpha = 0.03$ solution without reaching the WD. This is incompatible with any accretion disc structure visible in Fig.~\ref{simul_1} where a cooling front is propagating inwards and reaching the WD. However, the $\alpha$ transition is not smooth. The cold disc behind the cooling front has $\alpha = 0.03$ while the disc before the cooling front has $\alpha = 0.3$. The transition of $\alpha$ values takes place in the cooling front itself. Let us imagine an accretion stream from the L$_1$ point. Such a stream can penetrate into the disc via overflow and does not need to reach the WD. Clumps in the stream hit the disc surface, and the radiation is released on the local thermal time scale. Due to the progressively decreasing $\Sigma$ (and disc height\footnote{Disc scale height $H = c_{\rm s}/\Omega_{\rm dyn}$, where $\Omega_{\rm dyn}$ is the dynamical angular frequency and $c_{\rm s} = \sqrt{kT/(\mu m_{\rm H})}$ denotes the sound speed, where $k$, $\mu$ and $m_{\rm H}$ are the Boltzmann constant, the mean molecular weight and the proton mass. Since $H \sim \sqrt{T}$, $H$ is larger in the hot disc. Therefore, $H$ behind the cooling front is lower than $H$ before it. The cooling front can act as a wall.} too) toward lower $r$ during the decline from an outburst (Fig.~\ref{simul_2}), the stream can progressively penetrate deeper until it reaches a certain limit not necessarily defined by the WD radius. Since the penetration of the stream would be possible because of the low $\Sigma$ of the cool disc left behind the cooling front, the variability can be generated only in the cool disc. Therefore, only the $\alpha = 0.03$ solution would be applicable, and it lies completely within the disc. Such a stream should penetrate progressively deeper, resulting in a decreasing $r$ of the source. The bottom panel of Fig.~\ref{frekv_vs_outb} shows a different behaviour. Apparently, the thermal time scale is a plausible explanation for $f_{\rm b}$, but its $r$ evolution in the disc is hard to interpret.

Another possible physical mechanism is the viscous process with typical time scale of
\begin{equation}
t_{\rm visc} = \frac{1}{\alpha} t_{\rm dyn} \left( \frac{H}{r} \right)^{-2},
\label{equation_viscous_time}
\end{equation}
where $H$ is the disc scale height, and $\alpha$ is the viscous parameter in the high state. For standard values of $H/r << 1$ the $f_{\rm b}$ source was localised below the inner disc radius which is not acceptable. Therefore, we adapted the parameter $H/r$ to get the lowest point equal the inner disc radius. Solution displayed in the bottom panel of Fig.~\ref{frekv_vs_outb} is for $H/r = 0.11$. Such disc is not any more a standard geometrically thin disc. With $\alpha$ value from the cold state, the situation is even worse, i.e. $H/r$ should be even larger than 0.11.

The viscous time scale is worth further discussion. The solution requires at least $H/r = 0.11$. Such disc is not any more geometrically thin which points toward an interpretation similar to that in the case of MV\,Lyr by \citet{scaringi2014} where the sandwich model is proposed. We can imagine that a corona surrounding the central parts of the standard geometrically thin disc is generating X-ray variability characterised by $f_{\rm b}$, and such X-rays are reprocessed into optical. However, \citet{dobrotka2023} searched for X-ray counterpart of the optical $f_{\rm b}$ in V1504\,Cyg using \xmm\ observations. The observation was realised during the decline from an outburst. The authors did not detect any $f_{\rm b}$ closer to the maximum, but it appeared closer to the quiescence instead. Since there is no optical high cadence light curve of the observed outburst by \xmm\, we can not precisely identify the outburst interval where the $f_{\rm b}$ appeared. Anyhow, the amplitude of the optical variability displayed in Fig.~\ref{AFP_parameters} allows such a two step behaviour, where $f_{\rm b}$ with low amplitude can be non-detected in the first part of the \xmm\ observation.

The viscous scenario can be considered differently. The viscous time scale described by Equation~\ref{equation_viscous_time} represents a time scale needed for an accretion non-homogeneity to travel from distance $r$ to the center. However, if we focus on local phenomena like turbulent bodies, the viscous time scale could be approximated as turbulent eddy size or its travel distance divided by local viscous velocity. Such time scale is much shorter than in Equation~\ref{equation_viscous_time} and can be localised anywhere in the accretion disc without need for large $H/r$. The whole accretion flow is turbulent, but it is natural to expect much more turbulent medium in unstable or transient regions. Such a region can be the cooling front or the inner disc edge where the physical characteristics of the matter are strongly changing. Therefore, from simulation in Fig.~\ref{simul_1} we extracted $r_{\rm k}$ values of the knee\footnote{Where the $\Sigma$ value strongly rises first and flattens after the knee.} at the cooling front and the inner disc edge. These $r_{\rm k}$ values are displayed as red circles in Fig.~\ref{frekv_vs_outb}. The y-axis scale are adapted for direct comparison with the $f_{\rm b}$ values.

The similarity of both time evolutions is unambiguous except for points from intervals 0 and 1. The point from interval 1 is not seen because it is out of the range, but clearly away from the measured value. The point from interval 0 is missing because there is no cooling front. Interestingly, the $r_{\rm k}$ values show a rising trend toward the end of the evolution approximately from day 2 when the inner disc starts to be evaporated. Such increase of $r_{\rm k}$ is expected from clear rising inner disc truncation in Fig.~\ref{simul_1}. However, this rise of $f_{\rm b}$ is not seen in PDS analysis, but it is seen in rising branch of the AFPs (Fig.~\ref{frekv_vs_outb}). The two branches of the AFP have similar $f_{\rm b}$, therefore they are blending into one structure in the corresponding PDS. If one branch of the AFP shows such a gradual increase of $f_{\rm b}$, and another does not, the gradual rise of $f_{\rm b}$ can be lost in the PDS because it is a mixture of the two branches of the AFP. Therefore, the rising $f_{\rm b}$ from day 2 seen in the rising branch of AFP is probably not a method artifact but a real behaviour possibly related to the increasing inner disc truncation. This is even more emphasized when displaying $\Sigma(r_{\rm k})$ values as a red line in the third panel of Fig.~\ref{frekv_vs_outb}. As a consequence the $f_{\rm b}$ from interval 2 can be associated with the propagating cooling front and the inner disc edge from the moment where the disc starts to be truncated. Such variability should be then generated by local physical phenomena like strongly turbulent accretion flow due to strong gradient in physical conditions at the cooling front or boundary between standard and evaporated disc.

Similar behavior to $f_{\rm b}$ can also be seen in amplitude of the variability depicted in Fig.~\ref{AFP_parameters}. The AFP amplitudes evolution changes around day 2. This time is consistent with start of the inner disc evaporation. However, the evolution of $A_{\rm r}$ and $A_{\rm d}$ does not show any plateau like $R_{\rm in}$ before the disc evaporation\footnote{Such plateau can be seen for $\tau_{\rm d}$ evolution in Fig.~\ref{AFP_parameters}, but due to large uncertainties we can not conclude the correlation with confidence.}. This suggests that even if the transition to truncation is rooted in the AFP, it is not related to $R_{\rm in}$ itself. The time evolution of $A_{\rm r}$ and $A_{\rm d}$ again follow the cooling front or inner disc edge after the truncation starts.

Even if such interpretation seems to be plausible, the two first $f_{\rm b}$ from intervals 0 and 1 does not agree with. Therefore, it is possible that these two $f_{\rm b}$ have different origin. The interpretation so far connected $f_{\rm b}$ to the cooling front or to the inner disc edge. $f_{\rm b}$ from the interval 0 has a clear reason to consider different origin. It does not have any cooling front, nor truncated disc. But the cooling front is already seen in the interval 1. Based on the evolution of the amplitude we can say that the larger is the cool disc, the larger is the amplitude. If the variability is connected to the cool disc behind the cooling front, the surface of the cool disc can be a clue. Such a surface does not exist for interval 0. Therefore, the source should be in the hot disc. Interval 1 can have too small or even negligible cool disc surface and the hot disc as a source dominates. But why should the hot disc, as the $f_{\rm b}$ source, be dominant only for the first two intervals, and not affect the rest? We can imagine a dynamic accretion flow of a reconstructing accretion disc after quiescent truncation. Such flow can be very turbulent. Such not yet stabilised disc $\Sigma$ profiles are seen in intervals 0, 1 and maybe 2 as shown in Fig.~\ref{simul_2}. All other $\Sigma$ profiles are very similar up to the cooling front, hence already stabilised. Interval 2 is still not completely settled down, but it has already more or less stabilised shape. Therefore, if such a dramatically changing $\Sigma$ profiles for intervals 0 and 1 are highly turbulent, the hot disc can be the $f_{\rm b}$ source explaining different values.

Finally, similar track of $f_{\rm b}$ evolution thanks to high quality \kepler\ data has been done for MV\,Lyr by \citet{dobrotka2020}. While $f_{\rm b}$ is decreasing during the transition from high to low optical state (except the very beginning) in V1504\,Cyg, it is rising in MV\,Lyr. This suggests different physical origin of $f_{\rm b}$ in the two CVs. \citet{scaringi2014} proposed a sandwich model for the nova-like MV\,Lyr where the inner standard geometrically thin disc is surrounded by geometrically thick corona. The observed $f_{\rm b}$ is generated in the corona as X-rays, and these X-rays are reprocessed by the underlying standard geometrically thin disc into optical radiation. \citet{dobrotka2023} proposed that during transition from high to low optical state the mass accretion rate drops causing drop of the energy generation and subsequent evaporation. Such corona can radially shrink and based on theoretical expectations (Fig.~3 of \citealt{scaringi2014}) the corresponding $f_{\rm b}$ should increase. However, such reprocessing scenario is very problematic because there is not enough X-ray power for the observed optical variability (\citealt{dobrotka2020}).

An alternative of an increasing $f_{\rm b}$ during the transition from high to low state can be based on intervals 0 and 1 in this work. $f_{\rm b}$ is increasing. For latter intervals, the cooling front or inner disc edge becomes dominant. Apparently, MV\,Lyr as nova-like system is different from a dwarf nova and the cooling front and inner disc edge may not be at work, or may not be strong enough. If such a transition in MV\,Lyr is not generated by cooling front but by gradual decrease of mass accretion rate due to rapid drop of mass transfer rate from the secondary, this can be the case of different $f_{\rm b}$ evolution. Such disc can be very dynamic, changing the $\Sigma$ profile very turbulently. Searching for the variability source in MV\,Lyr is beyond the scope of this work, but we conclude different disc evolution in state transition in nova-likes and dwarf novae.

\section{Possible inconsistencies in simulations}
\label{simulation_inconsistencies}

Top panel of Fig.~\ref{frekv_vs_outb} compares the simulated outburst with the observed one. Clearly, the behaviour is significantly different in the declining phase. This requires deeper consideration, because if the basic light curve is not described properly, the question is whether we can trust the other simulated parameters used in previous discussions. Such a light curve shape, where brightness decline accelerates toward quiescence while it should decelerate accordingly to observations, is not new. Because of the roughness of current modelling, such discrepancy is generally accepted (e.g. \citealt{lasota2001}). Since we do not have a better model, we must rely on some reference stages of the outburst in the observed and simulated evolution.

\begin{figure}
\resizebox{\hsize}{!}{\includegraphics[angle=-90]{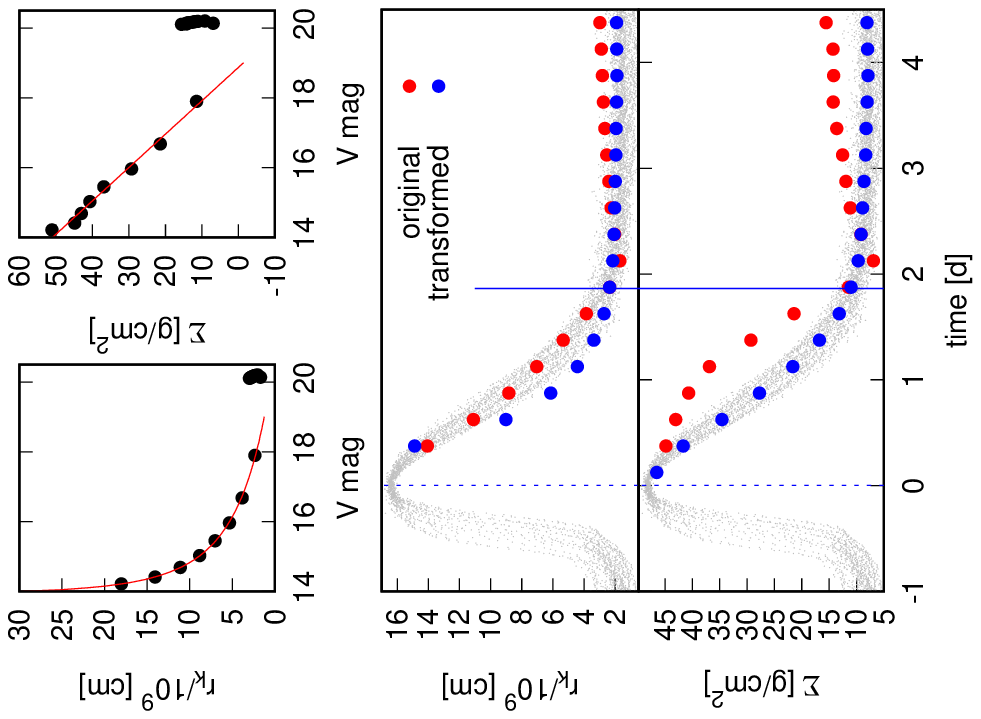}}
\caption{Original vs transformed $r_{\rm k}$ and $\Sigma$ evolutions compared to \kepler\ data. Upper panels - correlations of simulated $r_{\rm k}$, $\Sigma$ with V magnitude (black points), with fits (red lines) to the declining part of an outburst. Middle and lower panels - original vs transformed $r_{\rm k}$ and $\Sigma$ from Fig.~\ref{frekv_vs_outb} using the correlations from the upper panels.}
\label{simul_transformed}
\end{figure}

Since the rise to outburst is very steep, and we do not study it, the first reference stage is the outburst maximum where the disc should have been rebuilt down to the WD. This stage (interval 1) is well simulated as shown in Fig.~\ref{simul_1}. Next reference stage is the decline itself. The overall brightness is a combination of the brightness of the hot and cold part of the disc. Clearly, this depends on the cooling front position, and a different brightness may suggest a different location of the cooling front. This may affect our interpretation. To test how the evolution of the cooling front distance $r_{\rm k}$ would look for the observed brigtness evolution, we searched for a correlation between the simulated magnitude and $r_{\rm k}$. This is shown in the upper left panel of Fig.~\ref{simul_transformed}. The data describing the decline from outburst were fitted with a power law\footnote{$r_{\rm k}$ = 2.43$\times$10$^{10}$/($V$ - 13.91)$^{0.25}$ - 1.48$\times$10$^{10}$, where $V$ is the brightness in magnitudes.}. Subsequently we used the resulting $r_{\rm k}$ relation for observed brightness\footnote{The brightness is not real, it is addapted for direct comparison with simulated brightness like in Fig.~\ref{frekv_vs_outb}. The real brightness is not important for us, as we are focusing on the shape of the evolution.} in the middle panel of Fig.~\ref{simul_transformed}. The transformed $r_{\rm k}$ evolution is deformed but still not far from the real outburst evolution. We performed the same for $\Sigma$, for which the relation with the simulated brightness (top right panel of Fig.~\ref{simul_transformed}) is linear\footnote{$\Sigma$ = -10.46\,$V$ + 197.45, where $V$ is the brightness in magnitudes.}. Naturally, as a result, the transformed $\Sigma$ follows the observed brightness evolution perfectly. This simple transformation test shows that even if the simulation does not perfectly describe the real shape of the outburst, the evolution of $r_{\rm k}$ and $\Sigma$ are more or less consistent with it. Before the transformation, $r_{\rm k}$ evolution was very similar to real outburst shape, while $\Sigma$ showed some deviation. After the transformation, it is vice-versa.

The simulation revision brings into question the thermal time scale as a possible source of $f_{\rm b}$ since its localisation can be close to the outer disc edge or it can even cross it (depending on $\alpha$ value). Our simulations place the outer disc edge at 0.38 - 0.46\,$a$, or 0.73 - 0.88\,R$_{\rm L1}$, with the primary Roche lobe radius R$_{\rm L1}$ calculated from \citet{eggleton1983} as
\begin{equation}
R_{\rm L1} = \frac{0.49q^{-2/3}}{0.6q^{-2/3} + {\rm ln}(1+q^{-1/3})}.
\end{equation}
The value of 0.38 - 0.46\,$a$ is in good agreement with that of another SU\,UMa dwarf nova. \citet{Neustroev2016} reported an outer disc radius of 0.45 - 0.52\,a in HT\,Cas. However, in SU\,UMa dwarf novae the disc can be smaller. \citet{vrielmann2002} measured a value of 0.53\,R$_{\rm L1}$ for V2051\,Oph. Such a disc has a radius 0.60 to 0.73 times that derived for V1504\,Cyg, which would place the outer disc edge to a distance of 0.23 - 0.34\,$a$. Such radii (0.34\,$a$ for the maximum, and 0.23\,$a$ for the quiescence) still allow the thermal time scale solution, or a large part of it, to be localised within the disc. Therefore, questioning the simulated outer disc radius does not change the fact that the thermal time scale is a possible solution to explain the origin of $f_{\rm b}$.

Another parameter to be discussed is the inner disc radius. It is defined by the WD radius, therefore it is independent of the simulation credibility. The radius after the evaporation can be questionable, which would influence the interpretation of the viscous time scale. Since this time scale is too short for a geometrically thin disc and localises the source within the WD itself before the evaporation, any further discussion would not change the previous conclusion, i.e. a geometrically thick disc is needed to get viscous time scale source out of the WD.

Finally, the time when the inner disc starts to be truncated must be also checked. We have already discussed the evolution of $A_{\rm r}$, $A_{\rm d}$, $\tau_{\rm r}$ and $\tau_{\rm d}$ depicted in Fig.~\ref{AFP_parameters}. The changes in the trend agree well with the start of the inner disc truncation. Moreover, $f_{\rm b}$ from the rising branch of AFP in the third panel of Fig.~\ref{frekv_vs_outb} shows a discontinuity immediately after the start of the truncation. Such a discontinuity supports rapid change in the physical conditions of the $f_{\rm b}$ source.

\section{Summary and conclusions}

We studied PDS break frequency $f_{\rm b}$ evolution in dwarf nova V1504\,Cyg during transition from an outburst to the quiescence. Such measurement is unique thanks to the high quality \kepler\ data. It complements similar measurement in the case of the nova-like system MV\,Lyr performed by \citet{dobrotka2020} also thanks to the \kepler\ observations.

During the outburst maximum the $f_{\rm b}$ appears at approximately log($f_{\rm b}$/Hz) = -3. After the maximum it sharply rises to log($f_{\rm b}$/Hz) = -2.72, and subsequently it declines smoothly to a quiescent value of log($f_{\rm b}$/Hz) = -3.38. The smooth decline from log($f_{\rm b}$/Hz) = -2.72 follows well the optical light curve decline shape. Using disc instability simulations we showed that the shape of the smooth decline agrees with radial distance evolution of the cooling front or the inner disc edge after the evaporation starts. Therefore $f_{\rm b}$ should be connected to the cool disc or its turbulent inner edge. The initial values close to log($f_{\rm b}$/Hz) = -3 do not follow the light curve shape and the disc does not have any cooling front (nor evaporated inner disc edge) or the cool disc is very small yet. This points to the hot disc as a potential source of the variability characterised by $f_{\rm b}$. Therefore, it is probable that two sources are present. The hot disc is dominant at the outburst maximum and the cool disc or its inner edge dominates as next.

Alternatively, a different source localised within the disc but not reaching the white dwarf (e.g. accretion stream overflow) and radiating on the thermal time scale is possible, but such a structure is still unknown.

Finally, dwarf novae and nova-likes are two subclasses of CVs. $f_{\rm b}$ in dwarf nova V1504\,Cyg decreases when transiting from optical high to low state, while it increases in the nova-like MV\,Lyr. However, both high and low optical states have the same physical characteristics of the disc. This different evolution points toward as-yet-unresolved differences in the accretion flow substructures.

\begin{acknowledgements}

AD and JM were funded by the EU NextGenerationEU through the Recovery and Resilience Plan for Slovakia under the project No. 09I03-03-V04-00378. We acknowledge constructive comments of the anonymous referee which helped to improve the manuscript and time scale discussion.

\end{acknowledgements}

\bibliographystyle{aa}
\bibliography{mybib}

\label{lastpage}

\end{document}